\documentclass[aps, twocolumn, superscriptaddress]{revtex4-1}
\usepackage{CJK}
\usepackage{mathtools}
\usepackage[normalem]{ulem}
\usepackage{graphicx}
\usepackage{hyperref}
\usepackage{amssymb}
\usepackage{amsmath}
\usepackage{booktabs}
\usepackage{braket}
\usepackage{color}
\usepackage{xcolor}
\usepackage{soul}
\usepackage{cancel}
\usepackage{algorithm}
\usepackage{algpseudocode}
\usepackage[switch]{lineno}

\begin{document}

\title{Inverse design of optical neural networks with gate-based quantum computers}

\author{Nikita Azevedo}
\affiliation{School of Physics, University of the Witwatersrand, Johannesburg, SA}

\author{Adwait Gaikwad}
\affiliation{Mandelstam Institute for Theoretical Physics, School of Physics, University of the Witwatersrand, Johannesburg 2050, South Africa}

\author{Mwezi Koni}
\affiliation{School of Physics, University of the Witwatersrand, Johannesburg, SA}

\author{ Emmanuel Azubuike}
\affiliation{School of Computer Science and Applied Mathematics University of the Witwatersrand Johannesburg, South Africa}

\author{Josh Snyman}
\affiliation{School of Computer Science and Applied Mathematics University of the Witwatersrand Johannesburg, South Africa}

\author{Pedro Ornelas}
\affiliation{School of Physics, University of the Witwatersrand, Johannesburg, SA}

\author{Ilya Sinayskiy}
\affiliation{Discipline of Physics, School of Agriculture and Science, University of KwaZulu-Natal, Durban 4001, South Africa.}
\affiliation{National Institute for Theoretical and Computational Sciences (NITheCS), KZN Node, University of KwaZulu-Natal, Durban 4001, South Africa.}

\author{Isaac Nape}
\email{isaac.nape@wits.ac.za}
\affiliation{School of Physics, University of the Witwatersrand, Johannesburg, SA}
\affiliation{Machine Intelligence and Neural Discovery Institute, University of the Witwatersrand, Johannesburg 2000, South Africa}

\begin{abstract}
\noindent
\textbf{Designing optical neural networks requires computationally intensive optimisation, while exploring alternative architectures can demand costly experimental modifications. Here, we introduce a modular, programmable quantum circuit platform for the inverse design of optical neural networks, enabling both the emulation of existing architectures and the discovery of new ones. By mapping optical Fourier transforms and phase modulation onto quantum Fourier transforms and trainable phase gates, we emulate a one-dimensional photonic integrated neural network and demonstrate structured-light classification across orthogonal and non-orthogonal mode sets, achieving accuracies of up to 100\% in noiseless simulations. Exploiting the modularity of quantum circuits, we augment the architecture with ancillary qubits, entangling gates and SWAP operations, showing that entangling operations accelerate training convergence and improve accuracy within noisy simulations. Crucially, we translate the augmented architecture back into the optical domain and demonstrate that the resulting optical network retains the convergence benefits. Our work establishes quantum circuit simulation as a versatile platform for photonic inverse design, enabling quantum-inspired architectural innovations to be translated into optical systems for communication, computation and sensing.}
\end{abstract}
\maketitle

\section*{Introduction}

Structured light \cite{forbes2021structured, nape2023quantum, forbes2025progress}, in particular photon fields that are encoded with spatial patterns, offers an unbounded alphabet for classical and quantum protocols, with applications in classical communications \cite{wang2012terabit}, quantum cryptography \cite{mirhosseini2015high}, classical and quantum computing \cite{perez2018first, cardano2015quantum, koni2024emulating, wang2025perturbation}. However, controlling and detecting these states can be challenging, since resource requirements scale with increasing dimensionality (i.e., the number of basis modes). Extensive effort has therefore been made to develop Deep Diffractive Neural Networks (D$^2$NNs) and Multi-plane Light Converters (MPLCs) for controlling classical/quantum structured light fields \cite{zhang2025structured, wetzstein2020inference} and can be integrated into chip-based photonic integrated circuits (PICs), forming PIC-ONNs (\cite{Zhang2021OpticalNeuralChip, Ashtiani2022OnChipPhotonicDNN, zhu2022space}). These integrated networks enable information processing through the controlled routing, interaction, and manipulation of light, and have subsequently been used for the detection of structured light \cite{butow2023photonic}.

In these approaches, the synthesis of optical elements is inspired by the architecture of artificial neural networks. Neural networks are, in general, variational (parametric) functions whose parameters are optimized to map specific inputs to target outputs. In non-integrated optical systems, linear operators act directly on the input optical field, implemented through cascaded phase-only modulation followed by free-space propagation. The action of these operators enables programmable mappings between structured-light fields ~\cite{morizur2010programmable,markowitz2024learning}. In integrated settings, these mappings are realized by various architectures, including Mach-Zehnder Interferometers (MZIs) as a mesh of on-chip waveguides, tunable beam couplers and optical phase shifters. By optimising the phase profiles of successive diffractive layers, or the internal MZI phase shifters, the overall architecture can be trained to realise prescribed input-output mappings \cite{sun2023review, a2025self}. Using this paradigm, a range of functionalities have been demonstrated, including handwritten-digit recognition~\cite{huang2021all, li2021all, zhu2022space}, optical field profiling~\cite{shen2024multiplane,shen2023multispectral}, the implementation of sophisticated mode conversions ~\cite{wang2021diffractive, brandt2020high, wang2024ultrahigh, wang2024polarization, kupianskyi2023high} and novel quantum state generation \cite{lib2024resource}. However, designing the required phase modulations remains computationally demanding; (i) training is typically performed on classical hardware and requires repeated evaluations of the forward model, often involving multiple fast Fourier transforms (FFTs) per iteration~\cite{bart2026efficient},  (ii) this computational burden is further compounded by architectural exploration, which requires training and evaluating multiple candidate configurations and is expensive if done directly on physical hardware.

On the other hand, gate based quantum computers that use discrete basis encoding (spins, neutral atoms, etc.) offer a promising route to multi-parameter optimisation, owing to their large state-encoding capacity, native parallelism, modularity and  scalability. In particular, operations such as the discrete Fourier transform (DFT), commonly evaluated using the fast Fourier transform (FFT), sit at the core of Fourier-optics simulations and the digital training of ONNs, and notably admit efficient quantum implementations through the quantum Fourier transform (QFT) \cite{cholsuk2024efficient}. The QFT can be implemented with a circuit depth that scales polynomially in $\log(N)$, compared with the classical $O(N\log N)$ scaling of the FFT, where $N \times N$ is the size of the input field, with $M=log(N)$ qubits to encode it. The QFT is also a central primitive in several gate based quantum algorithms associated exponential—speedups, including Shor’s factoring algorithm~\cite{shor1994algorithms}, quantum data fitting~\cite{wiebe2012quantum}, algorithms for solving multi-variable linear systems of equations~\cite{harrow2009quantum}, and several quantum machine-learning algorithms~\cite{biamonte2017quantum}. It is therefore natural to ask whether these computational advantages and modularity can be transferred to the inverse design of optical neural networks and photonic circuits, specifically where propagation or Fourier transforms form a bulk of the key computing operations. This question is particularly timely, as recent work has shown that one- and two-dimensional paraxial optical propagation can be efficiently implemented on gate-based quantum hardware using phase and controlled-phase qubit gates~\cite{cholsuk2024efficient}.

Here, we introduce a modular and adaptable quantum circuit platform for the inverse design of optical neural networks (ONNs), enabling both the emulation of existing optical architectures and the discovery of alternative designs. By establishing a direct correspondence between the Fourier transforms (FTs) and phase modulations underlying diffractive optical computing and their quantum counterparts, namely quantum Fourier transforms (QFTs) and parametrised phase rotation gates, we formulate the design problem within a hybrid quantum-classical variational optimisation framework. As a proof of principle, we construct a one-dimensional quantum neural network (QNN) that emulates a photonic integrated circuit-based optical neural network (PIC-ONN) and train it to classify Hermite–Gaussian (HG) and Laguerre–Gaussian (LG) spatial modes, as well as non-orthogonal superpositions thereof. Exploiting the inherent modularity of quantum circuits, we subsequently augment the architecture with entangling gates, SWAP operations and ancillary qubits, enabling the systematic exploration of computational architectures beyond the original optical design. We show that introducing entangling operations not only leads to improved accuracy within noisy simulations but also accelerates training, leading to earlier convergence. Crucially, by mapping the augmented quantum architecture back onto its optical counterpart, we demonstrate that the resulting optical network inherits the same convergence benefits. All quantum circuits are implemented in Qiskit and evaluated using noiseless quantum simulations. Although demonstrated here for a one-dimensional PIC-ONN, our framework readily extends to two-dimensional Fourier transforms underlying diffractive deep neural networks (D\(^2\)NNs). Our work establishes quantum circuit simulation as a versatile resource for photonic inverse design, where the rich repertoire of quantum operations can be exploited to discover, optimise and translate new computational architectures into the optical domain.

\section*{Results}
\begin{figure*}[t!]
\centering
\includegraphics[width=1\linewidth]{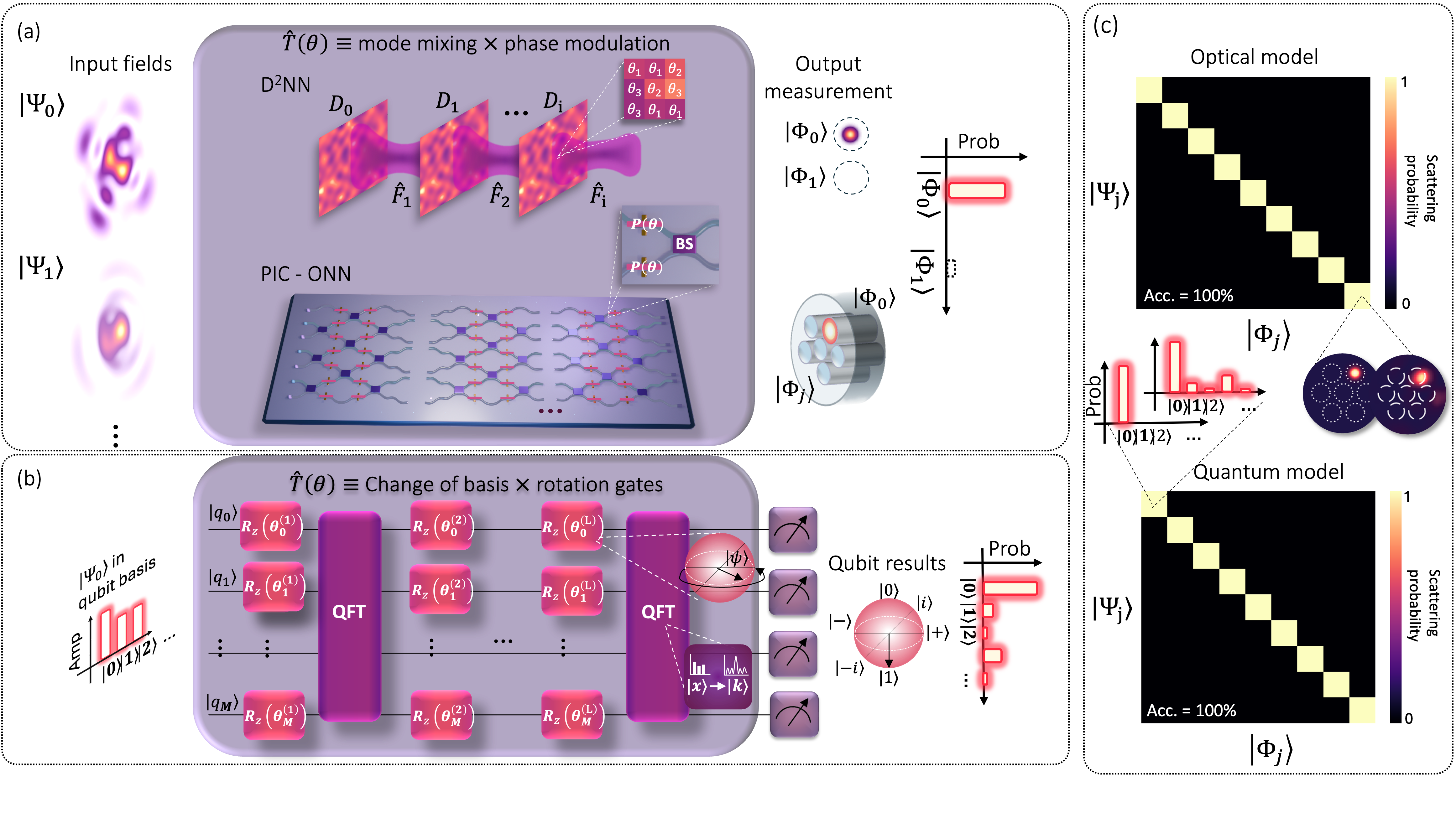}
\caption{\textbf{Inverse design of an optical neural network using a qubit-based quantum machine}. (a) Two optical neural networks capable of classifying complex structured light modes are illustrated. Independent structured light modes, $\ket{\Psi_j}$, are mapped to unique labels using two types of optical neural networks (ONNs): a Deep Diffractive Neural Network (D$^2$NN) and a fiber based Photonic Integrated Circuit (PIC-ONN). The D$^2$NN utilizes optical diffraction for classification and phase modulation, which is effectively a two-dimensional Fourier transform ($\hat{F}$) applied to the input optical field. In contrast, the PIC-ONN couples the input modes into discrete waveguide channels via a fiber interconnect, applying an integrated one-dimensional Fourier transform on-chip (implemented by a network of waveguides and beam-splitters, BS) followed by parametric phase modulators ($P(\theta)$) that can be trained.  (b) An equivalent version is shown but mapped onto qubits where the Fourier transforming capability of the physical neural networks are replaced by quantum Fourier transforms (QFT) while the phase modulations are replaced with rotational phase gates ($R_z(\theta)$). The input modes ($\ket{\Psi_j}$) are encoded into the quantum state of our circuit via amplitude encoding, where the intensity of each pixel is encoded into the amplitude of each computational basis state. The  circuit encoding an approximation of $\hat{T} (\mathbb{\theta})$ (mimicking the physical ONN), maps the input states $\ket{\Psi_j}$ to one unique label state $\ket{\Phi_j}$. The trainable parameters $(\mathbb{\theta})$ can now be found  using an optimization procedure. (c) Once the circuit parameters are found, the confusion matrix which is constructed using the overlap between the measured probability amplitudes in the computational basis of the circuit and the target distribution, can be used to construct a confusion matrix. The extracted amplitudes model the output measured intensities of the optical network, i.e. a single nonzero probability amplitude corresponds to a singe fiber arraying (or Gaussian mode) triggering a detector.}
\label{fig:concept}
\end{figure*}

\subsection{A unifying model for diffractive and integrated circuit optical networks}

The goal is to introduce a qubit-based model for designing and synthesizing optical neural networks. To illustrate this, we will use the common example of building physical neural networks that can be used to recognize complex patterns of light, as illustrated in Fig. \ref{fig:concept} (a). The building blocks of these networks can be free-space diffraction with precomputed (or programmable) phase masks, forming the layers of non-integrated Deep Diffractive Neural Networks (D$^2$NNs). For Photonic Integrated Circuit (PIC) approaches, fibres, beam-splitters and phase shifters act as building blocks. In both settings, the system implements a parametric transformation, $\hat{T}(\bar{\theta})$, whose adjustable phases, $\bar{\theta}$, are learned through optimization. The aim is to map each complex input mode, $\ket{\Psi_j}$, to a spatially distinct output mode, $\ket{\Phi_j}$: a Gaussian field at a unique position in free space (D$^2$NNs) or a mode in a designated fibre output port (PIC-ONNs). In either case, this reduces mode recognition and classification into a simple detection problem, where the detector that clicks identifies the corresponding input mode. While there are several ways to compose these networks, a unifying framework for representing these two approaches (D$^2$NNs and PIC-ONNs) follows from the universal composition of linear operators from diagonal and circulant matrices. This decomposition allows one to express any operator as a matrix decomposition (e.g., the Fourier transform \cite{huhtanen2015factoring}) and is common to diffractive (\cite{kupianskyi2023high}) and integrated circuit \cite{markowitz2024learning} approaches. Therefore the physical network can be factorised as
\begin{equation}
    \hat{T} \approx F D_{L-1} \cdots F D_1 F D_0 F,
    \label{eq:networkdecomp}
\end{equation}
where $F$ is a fixed mode-mixing transformation, encoding a Fourier transform, and $D_m(\bar{\theta}_m)$ is the diagonal matrix that encodes the trainable phase parameters ($\bar{\theta}_m$) in every $m= 0, 1, ..., L$ layer of the network. These matrices are diagonal in whichever basis is used to represent the modes, for e.g., spatial position or fiber port index. These diagonal phase operators can correspond to spatial phase modulations (on printed optics) in diffractive networks, modulating the incoming beam after a finite propagation distance, or to voltage-controlled phase shifters, which are thermally modulated to tune phase in integrated photonic circuits.
Because the decomposition is universal, it is used for numerous optical mode conversion and operator synthesis (~\cite{reck1994experimental,kupianskyi2023high,markowitz2024learning,markowitz2025photonic}).  Determining the optical transformation that solves such tasks is a nontrivial inverse-design problem.
While this provides a suitable decomposition, training these networks presents two challenges: (i) the phase parameters must be optimised jointly, as their effects on the output are coupled through interference, and (ii) the computational cost grows with spatial resolution, network depth and training dataset size.
\\
Each training iteration requires repeated evaluation of the propagation operators (Fourier transforms) across the layers to compute the outputs, as well as gradients used to update the phase parameters. Therefore, given $N \times N$ pixel grids and $L$ training layers, the complexity associated with training the network is in the order of $O(L N^2\log(N))$, regardless of the optimisation strategy \cite{bart2026efficient}. This growth law is generally fixed by the cost associated with implementing the (fast) Fourier transforms ($O(N^2\log(N))$). Qubit-based quantum computers can implement the Fourier transform operator more efficiently ($O(\log(N)^2)$), and therefore provide a route to modeling the Fourier-propagation component of these networks with complexity of $O(L (\log(N))^2)$.

\begin{figure}[t!]
\centering
\includegraphics[width=1\linewidth]{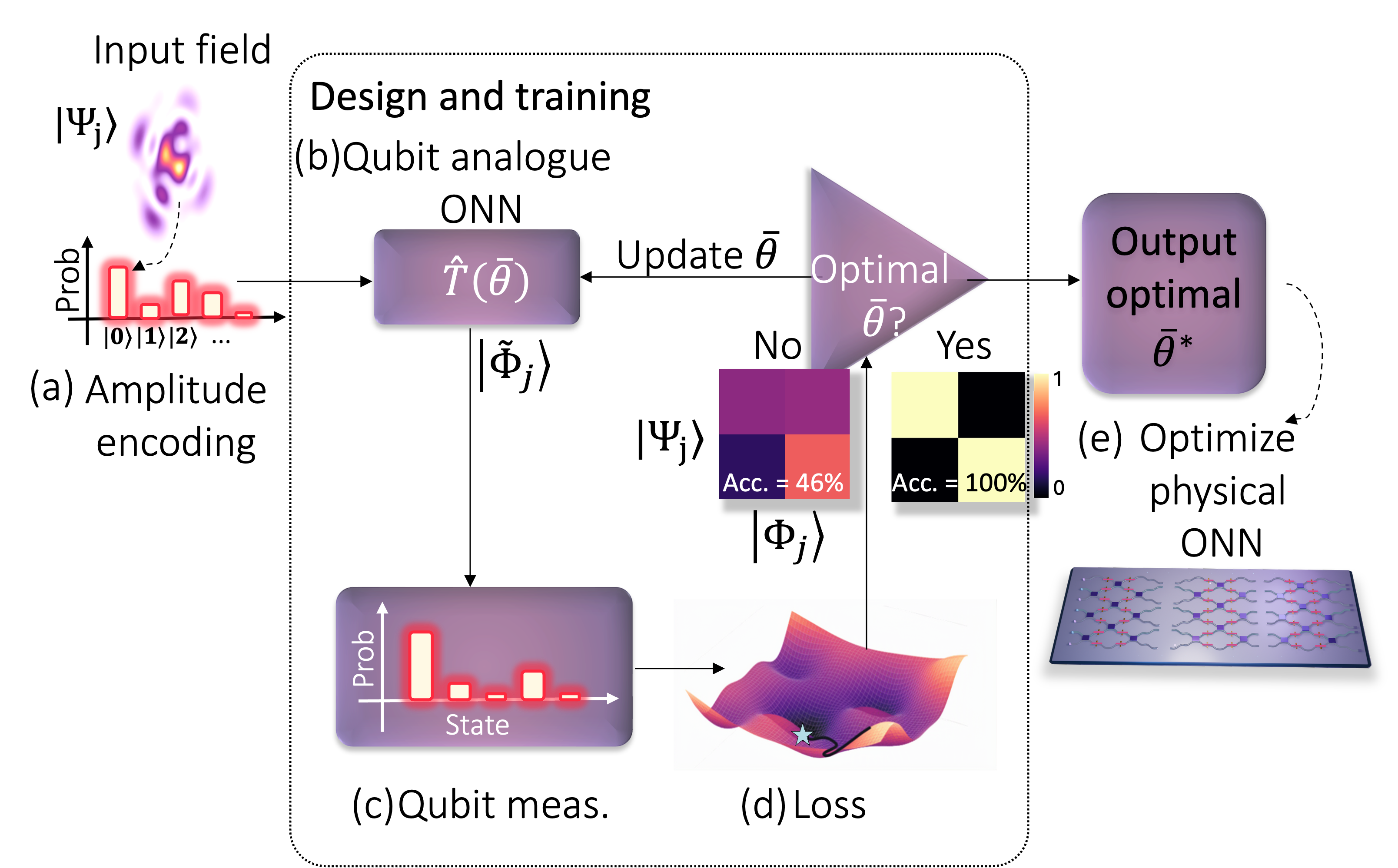}
\caption{\textbf{Hybrid training model for the Qubit analogue}. The network is trained using a Variational Quantum Algorithm (VQA). (a) The intensity values of each pixel comprising mode $\ket{\Psi_j}$ is encoded into the amplitudes of the qubit states. (b) The encoded input state is fed into the parameterised quantum circuit that approximates the optical operator ($\hat{T}(\bar{\theta})$). The circuit  then produces the state $\ket{\Phi_j(\mathbf{\theta})}$ and  (c) the output probability distribution in the computational basis are passed to (d) the classical optimizer,  minimizing the loss function ($L(\mathbf{\theta})$) which penalises differences between the target $(\ket{\Phi_j(\mathbf{\theta})})$ and circuit output  $(\ket{\tilde{\Phi}_j(\mathbf{\theta})})$ probability distributions. As this error shrinks, the confusion matrix converges toward a diagonal, meaning the circuit's predictions increasingly match the true targets. (e) Once the optimal parameters $\bar{\theta}^*$ are found, the physical circuit can then be synthesized or improved using the output circuit parameters.}
\label{fig:VQA}
\end{figure}

\subsection{The gate based twin model}
In Fig.~\ref{fig:concept}(b), we show a construction of a gate-based quantum circuit that mirrors our ONNs, following  Eq. \eqref{eq:networkdecomp}. The circuit can be represented as
\begin{equation}
\hat{T}(\bar{\theta}) =  \text{QFT}\cdot R^{\otimes M}_z(\bar{\theta}_L) \cdot \text{QFT} \cdot R^{\otimes M}_z(\bar{\theta}_{L-1}) ...\text{QFT} \cdot R^{\otimes M}(\bar{\theta}_{0}).
\end{equation}
The phase shifts in the physical network are mapped to parameterised single-qubit rotation gates $R^{\otimes M}_z = \bigotimes_M R_z(\bar{\theta}_{Ln})$. The propagators, or mode mixers, are represented by QFT blocks, acting on $M$ qubits mapping onto a $d = 2^M$ dimensional Hilbert space ($\mathcal{H}^{d}$).

The quantum equivalent of the ONN is now represented using modular circuit components that can be adjusted and modified. For simplicity, we illustrate the one-dimensional case, where the position-dependent field amplitudes (equivalently, the features) ($\ket{\Psi_j}$) are mapped to one-dimensional vectors, illustrated in Fig. \ref{fig:concept}(b), and subsequently encoded into the amplitudes of the basis elements spanning the qubits' Hilbert space (see Methods section). This choice physically resembles the one-dimensional PIC-ONN, where the fiber array maps the fields into a 1D fiber network that encodes the ONN (see Supplementary material). Note that the methods introduced in Ref.~\cite{cholsuk2024efficient} can be used to extend the scheme to two spatial dimensions so the circuit maps can simulate a D$^2$NN. The network is iteratively trained to map onto the target modes $\ket{\Phi_j}$ (equivalently, the labels). The detailed iterative training procedure is outlined in the next section.

\begin{figure*}[t!]
	\centering
\includegraphics[width=\linewidth]{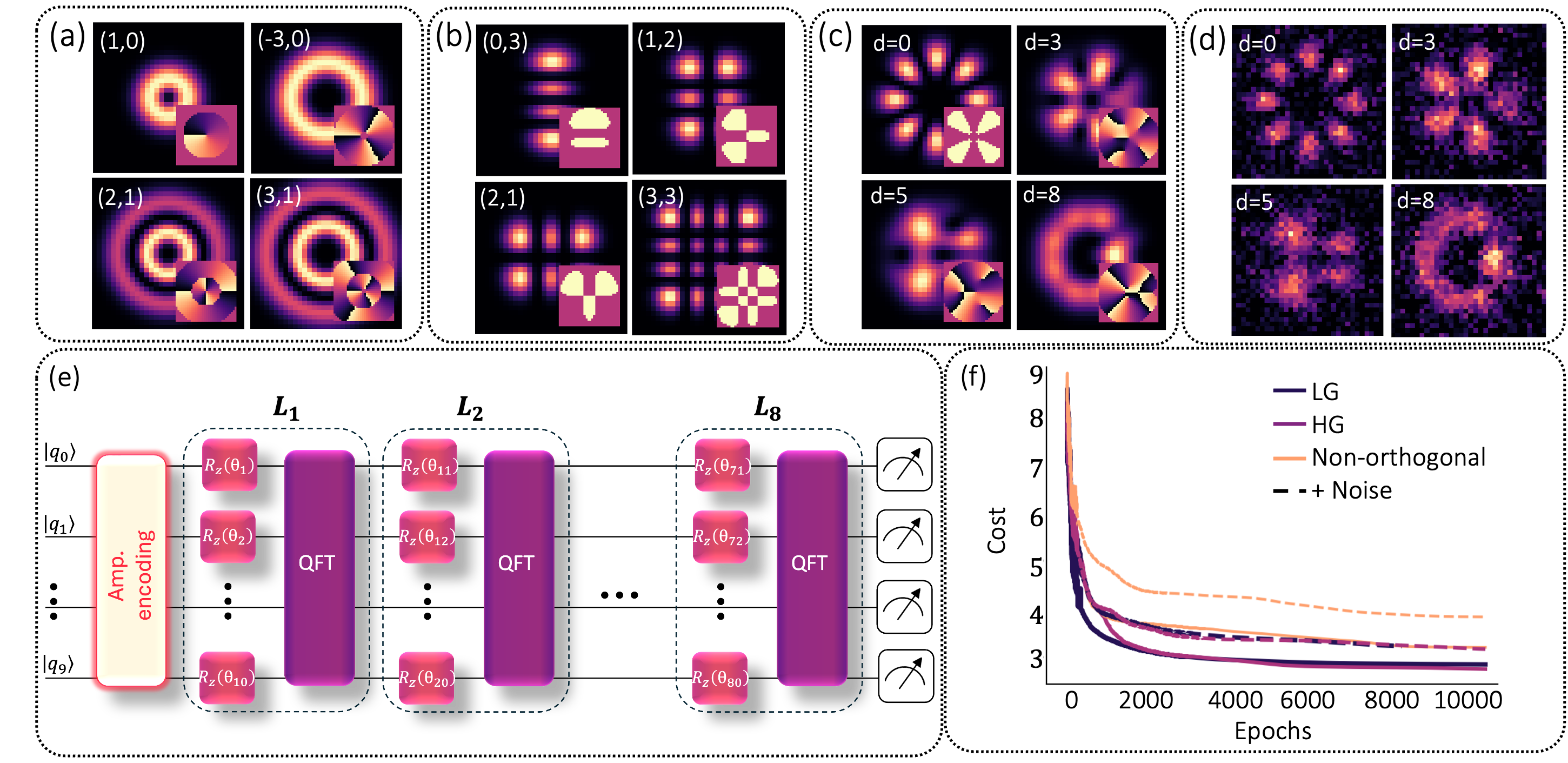}
\caption{\textbf{Data preparation and training}. Example sample dataset of the modal sets that were used, i.e. (a) LG, (b) HG, and  (c) non-orthogonal mode sets, composed of superpositions of LG modes, and  the same set, is shown with (d) noise added to the intensity and phase of the non-orthogonal mode sets. (e) Circuit composition showing the feature encoding using amplitude (Amp.) encoding and subsequent variational layers $L_1, \ L_2... L_{8}$ composed of the interlaced QFTs and variational rotational-z gates. The variational layers encode the operator ($\hat{T}(\bar{\theta})$) that approximates the physical ONN. Each layer has 10 rotational gates and therefore 10 variational parameters. There are 80 training parameters in total. (f) Loss function versus epoch for each mode family shown with and without noise.}
\label{fig:modepreptraining}
\end{figure*}

\begin{figure*}[t!]
	\centering
\includegraphics[width=\linewidth]{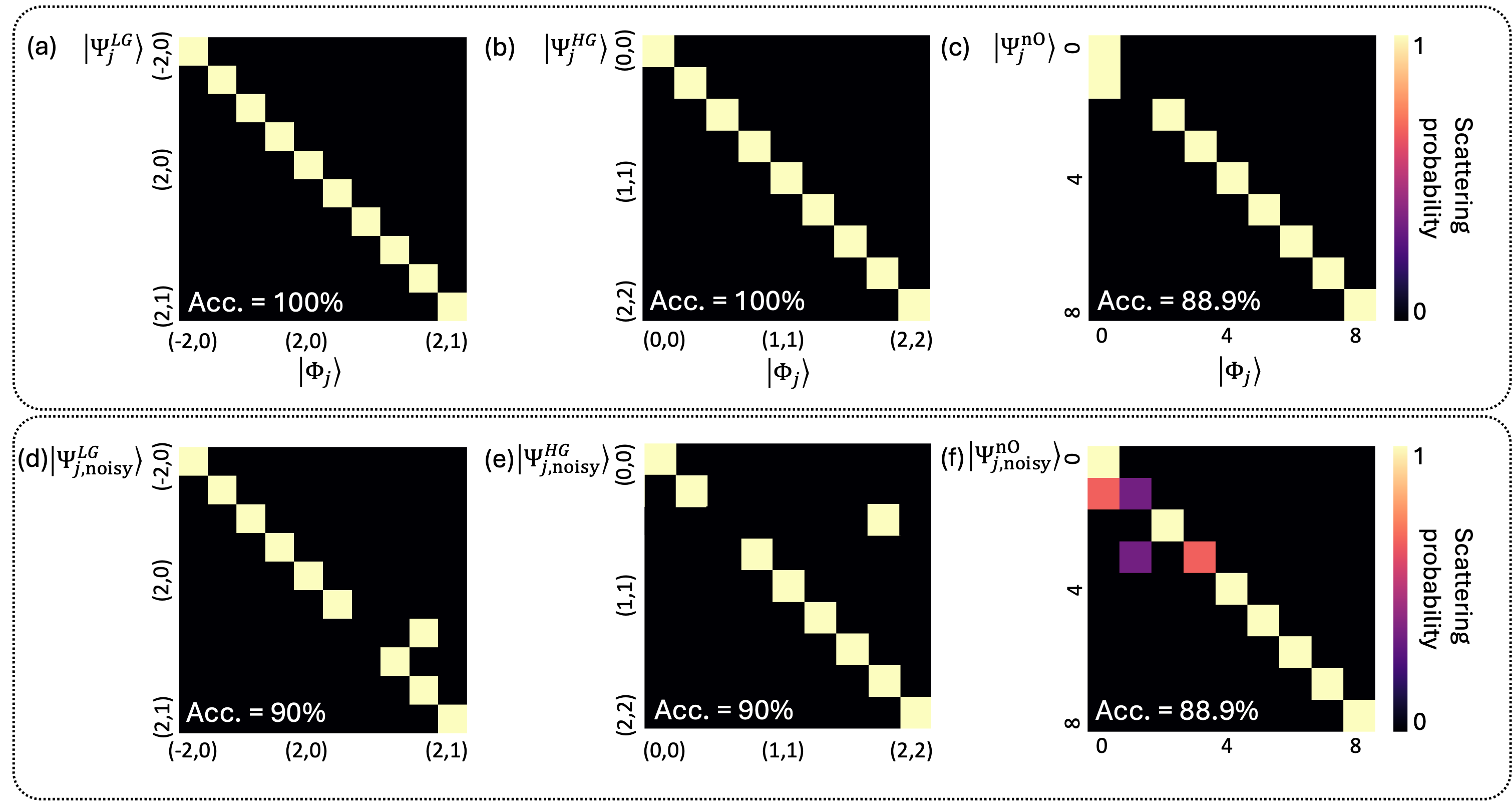}
\caption{\textbf{Demonstration of quantum analogue classifier}. Confusion matrices without noise added to the fields for each mode family: (a) LGs, (b) HGs, and (c) nonorthogonal set, showing the test evaluation for the training procedure. Confusion matrices with noise percentage of 15\% added to the data sets for each mode family for the (d) LGs, (e) HGs, and (f) nonorthogonal set.  }
\label{fig:Results1}
\end{figure*}

\begin{figure*}[t]
        \centering
        \includegraphics[width=\linewidth]{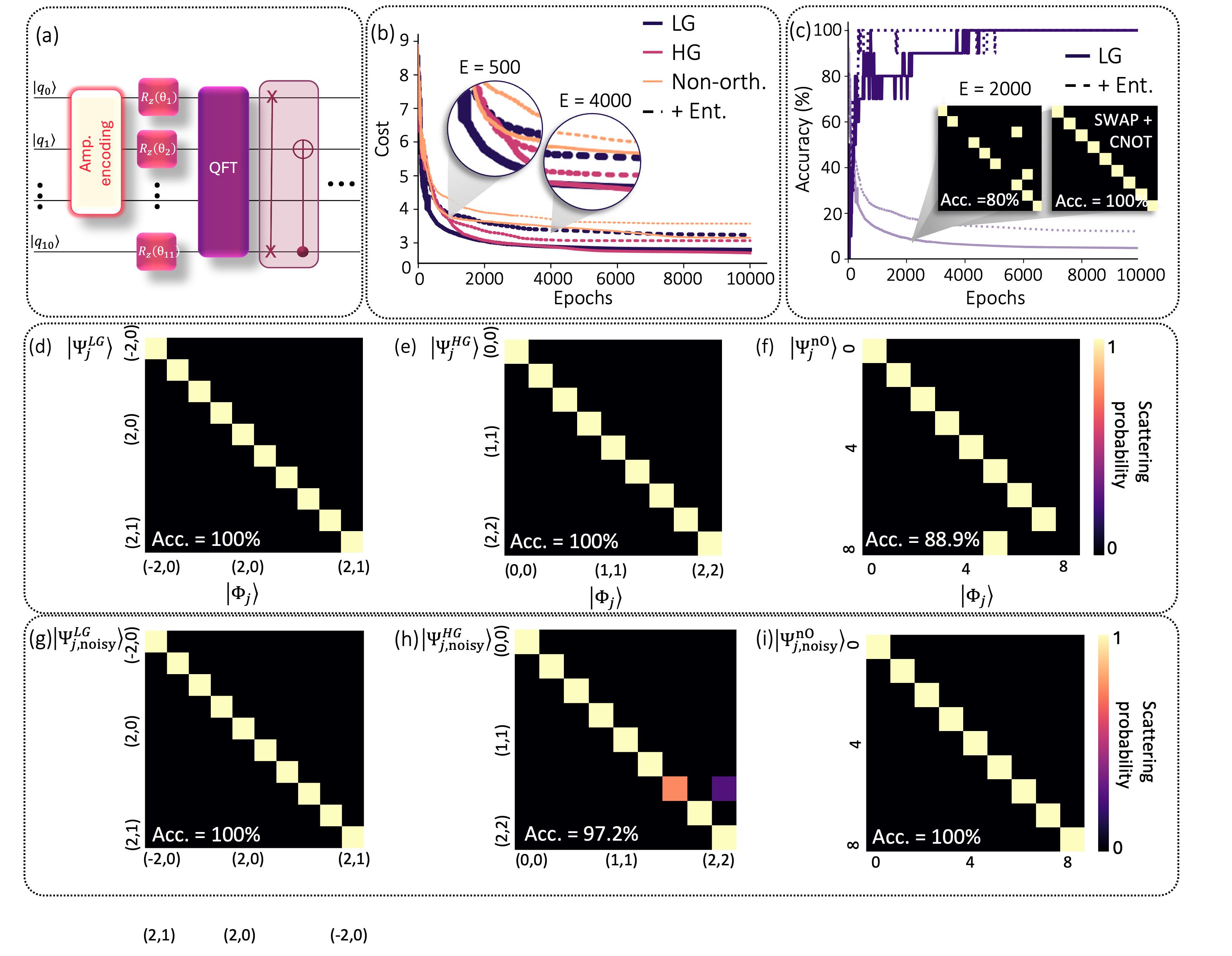}
    \caption{\textbf{Quantum circuit level engineering of the ONN}. (a) Adding additional degrees of freedom (i.e. polarisation modulations) and pixel permutations to the physical ONN can correspond to adding ancillary qubits and two qubit gates (CNOT and SWAP operations) to the QNN analogue model. (b) Loss vs epoch for the LG, HG and nonorthogonal basis given these modifications. Insets illustrate that training without entanglement reaches lower cost values than with entanglement (at 500 epochs) and training with entanglement plateaus faster (at 4000 epochs). (c) The confusion matrices associated with the training procedures for LG modes (with and without entanglement) are shown at 2000 iterations. (d)-(f) Corresponding confusion matrices after 10000 iterations for the LG basis, HG basis and nonorthogonal basis modes,  respectively. (g)-(i) Confusion matrices after the same number of iterations given $15\%$ noise added to the amplitudes.}
    \label{fig:Entanglement_Results}
\end{figure*}
 As in the optical model, the model's ability to map input modes to the correct output modes is evaluated by checking the overlap (or, in the qubit-model, cross entropy) between output and target states and summarizing it in a visibility (or confusion) matrix, as seen in Fig.~\ref{fig:concept}(c). In the optical version, the trained model's output bins are compared with the target bins, and the amount of light collected in the correct bin is evaluated. In the quantum version, the same overlap is computed, but instead the measured bit-string distributions are compared with the target computational basis state.

\subsection{Training the quantum network}
Once the input (feature states, $\ket{\Psi_j}$) and output (label states, $\ket{\Phi_j}$) fields are mapped onto their qubit equivalent, the training procedure can be implemented (see Methods Sec. \ref{sec:Encoding method} for details).  Figure~\ref{fig:VQA}~ shows a graphical  summary of the iterative training procedure that we follow. This procedure can, in general, be used to learn the parameters, $\bar{\theta}$, defining the final operator $\hat{T}(\bar{\theta})$ which is used to solve the underlying optical problem. Accordingly, the model is trained through a hybrid quantum--classical optimization loop, in which an input state, $\lvert\Psi_j\rangle$, encoded into the qubit amplitudes (Fig. \ref{fig:VQA} (a)), is first processed by the parameterized quantum circuit (encoding $\hat{T}(\bar{\theta})$), which is governed by a set of trainable rotation angles, $\bar{\theta}$. The resulting measurements encode the predicted output states, $\lvert\widetilde{\Phi}_j(\bar{\theta})\rangle$, which is then measured in the logical basis (Fig. \ref{fig:VQA}(c)), producing a probability distribution, and subsequently passed to a classical optimizer that evaluates the loss function (Figure~\ref{fig:VQA}(d)) and determines an updated parameter set.

For each input state, the probability of observing the correct, non-overlapping logical label state is given by
\begin{equation}
    p_{jk}(\bar{\theta})  =  \left| \braket{\Phi_k|\widetilde{\Phi}_j( \bar{\theta})} \right|^2, \end{equation}
where $\lvert\Phi_k\rangle$ denotes the target state associated with the $k$th logical label $\ket{k}$. In the ideal setting, successful training implies that \begin{equation}
    p_{jk}(\bar{\theta})\approx \delta_{jk},
\end{equation}
over the entire dataset, such that every input state is mapped onto its unique corresponding label state. In this case, the matrix of scattering probabilities ($p_{jk}$) approaches the identity matrix as was illustrated in Fig. \ref{fig:concept} (c). To achieve this mapping, we minimize the negative log-likelihood cost function
\begin{equation}
    \mathcal{L}(\bar{\theta})
    = -\frac{1}{S} \sum_{j=1}^{S} \log\!\left[p_{jj}(\bar{\theta})\right],
    \label{eq:loss}
\end{equation}
where $S$ is the size of the training set.
Negative-log-likelihood is the standard loss for training a model that outputs a probability distribution over discrete classes \cite{bishop2006pattern}, and has
been used to train parameterized quantum classifiers
(\cite{arthur2022hybrid, zhu2019training}) and physical optical neural networks \cite{mengu2019analysis} that perform multi-label classification. Mean square error (MSE) can also be used \cite{li2021all} as an alternative.

To this end, sets that are not perfectly distinguishable, i.e.,
non-orthogonal modes, are traditionally classified by applying a
nonlinear activation function to the output bit-string distribution. In fact, in most hybrid optical neural networks, optics is mainly used for linear operations, and nonlinear functions are usually implemented electronically in post-processing \cite{mengu2019analysis} as nonlinear optical activation functions are still in their infancy for ONNs.  In
our training procedure, the interference generated by the QFT gate
composition, together with the additional entanglement introduced into
the circuit, improves the trainability of the circuit for classifying
non-orthogonal data sets without the need for an activation function. This provides an alternative to conventional
classical activation-based architectures, and can inform the design of ONNs for the classification of non-orthogonal sets.

As shown in Fig. \ref{fig:VQA}(d), the quantum--classical loop is repeated until the loss converges or a predefined stopping criterion is reached. Subsequently, upon training the network, the updated parameters are returned and the final optical circuit parameters $\bar{\theta}^{*}$, which define the learned quantum model, are then used to inform the design or optimisation of the physical ONN (Fig. \ref{fig:VQA}(e)). Specifically, the direct correspondence between the quantum model and the ONN enables the phase-modulation layers to be used to study and inform their design, or to improve the overall structure of the ONN.

\subsection{Demonstration with orthogonal and non orthogonal states}
To demonstrate our procedure, we classified collections of Laguerre Gaussian (LG)  and  Hermite Gaussian (HG) modes which are known to have azimuthal and cartesian symmetries and are used across numerous applications. The LG basis modes, LG$^{|\ell|}_{p}(r, \phi)$ are defined in polar coordinates and have an azimuthal phase profile characterised by the topological charge $\ell$ and radial nodes characterised by $p$. The HG modes, HG$^{m}_{n}(x,y)$ have cartesian symmetry and are characterised by $m\in \mathbb{Z}^{+}$ and $n\in \mathbb{Z}^{+}$ nodes defined in the $x$ and $y$ cartesian directions of the fields. Fig. \ref{fig:modepreptraining}(a) (LG), Fig. \ref{fig:modepreptraining}(b) (HG) present selected example amplitudes and phases of each mode family.

Accordingly, we used 12 samples in the case of LGs and the non-orthogonal set, and 16 samples for HGs. HGs required a larger training sample due to the additional spatial structure of higher-order Hermite-Gaussian profiles, which we hypothesize increases inter-class overlap in the encoded feature space. We split the sets into 75\% training and 25\% testing. Furthermore, we also prepared a non-orthogonal set of modes, shown in  Fig. \ref{fig:modepreptraining}(c), that were constructed from superpositions of LG modes following the procedure in \cite{agnew2014discriminating} as they have a controllable degree of overlap (See Methods Section and Supplementary info). These modes are known to be indistinguishable using traditional state measurement procedures.  We also tested the model's ability to classify the same mode sets in the presence of noise, thereby mimicking perturbations that can arise in
realistic structured-light measurements. Random noise with an amplitude
equal to 15\% of the maximum beam intensity was applied across the
transverse field profile, perturbing both the intensity and phase of the
encoded modes (see Supplementary Material for details). An example of
the resulting perturbed non-orthogonal mode set is shown in
Fig.~\ref{fig:modepreptraining}(d). Finally, once the modes sets were prepared (following the steps in the Methods Section), we used amplitude encoding to map the pixel intensities of the modes into the amplitudes of the total qubit state, with basis states the size of the grid the input states are mapped onto, i.e. $Q \in \mathcal{Z}$ qubits maps onto a $2^{Q/2} \times 2^{Q/2}$ spatial grid. The corresponding circuit which includes the feature encoding, interlaced layers of trainable rotation gates and the propagation gates (QFT) are shown in Fig. \ref{fig:modepreptraining} (e), with a detailed gate level expansion shown in the Supplementary info.

We implemented the circuit and training procedure in Qiskit v2.5.1 using $Q=10$ qubits and $L=8$ variational/trainable layers (See Appendix for more details), which was executed in simulation mode with each layer containing 10 trainable parameters. The training is summarised in the Methods while the detailed  algorithm pseudocode can be found in the Supplementary info. In the present version, the normalised complex field vectors were prepared through an explicit gate-level state-preparation circuit using Qiskit's \texttt{initialize} routine. At each iteration, the parameterized circuit was evaluated for each input state to obtain the output probabilities ($p_{jk}(\bar{\theta})$),  which were then used to evaluate the loss function in Eq.~\eqref{eq:loss}. The circuit parameters were updated using the COBYLA optimizer in Python and was the chosen optimizer for all tested mode families. This optimiser is gradient-free and is commonly used in variational circuit training demonstrations. We deliberately focused on a single optimiser to study the model itself, rather than differences arising from alternative optimisation procedures. While we did not test multiple optimisers, this can readily be explored in future work.
Figure \ref{fig:modepreptraining} (f) shows the history plot for the training procedure with 10K epochs implemented for each mode set. The cost decreases monotonically for all three mode sets, with the LG and HG losses converging to a comparably low value within the first few thousand iterations, while the non-orthogonal set exhibits a slower decline consistent with the higher pairwise state overlap inherent to its construction. For the non-orthogonal modes, no activation function was applied on the output measurements $p_{jk}$. The resulting confusion matrices are presented for the LG, HG and non-orthogonal mode families in Fig. \ref{fig:Results1}. These matrices approach ideal behaviour during training, tending towards an identity matrix, as seen in Fig.  \ref{fig:Results1} (a), Fig. \ref{fig:Results1} (b) and \ref{fig:Results1} (c) respectively. The LG and HG modes are classified with a $100\%$ accuracy, whereas the non-orthogonal modes were classified with an accuracy of $~89 \%$. Looking closely at the
confusion matrices, there is only 1 detected misclassified
mode in the non-orthogonal case.

Subsequently, we trained the network to distinguish between the noisier samples from each mode family, as previously defined. The LG and HG dataset obtain a high classification accuracy of $~90\%$, as shown in Fig.~\ref{fig:Results1} (d) and (e), respectively, demonstrating complete robustness for this mode set under the applied noise level. For the non-orthogonal examples, with results shown in Fig.~\ref{fig:Results1} (f), the accuracies remain unchanged at 88.9\%, with only minor off-diagonal contributions in the confusion matrices. Overall, it is clear that reliable state classification of the tested modal datasets is possible even in  the presence of moderate noise or perturbations to the field amplitudes. Therefore, this demonstration shows that the circuit can be trained and that it can make reliable predictions while maintaining high classification accuracy when tested under the same hyperparameter conditions (epochs, gates, layers and gate counts) as the noiseless examples.

Now that we have verified that the circuits can be trained to distinguish orthogonal and nonorthogonal states following a circuit construction that is inspired by the physical ONN model, we explored the utility of quantum circuits for investigating modifications to optical neural networks, i.e. using the quantum model to study alternative ONN architectures and modifications.

\subsection{Architectural exploration through circuit level engineering}

\begin{figure*}[t!]
\centering
\includegraphics[width=0.95\linewidth]{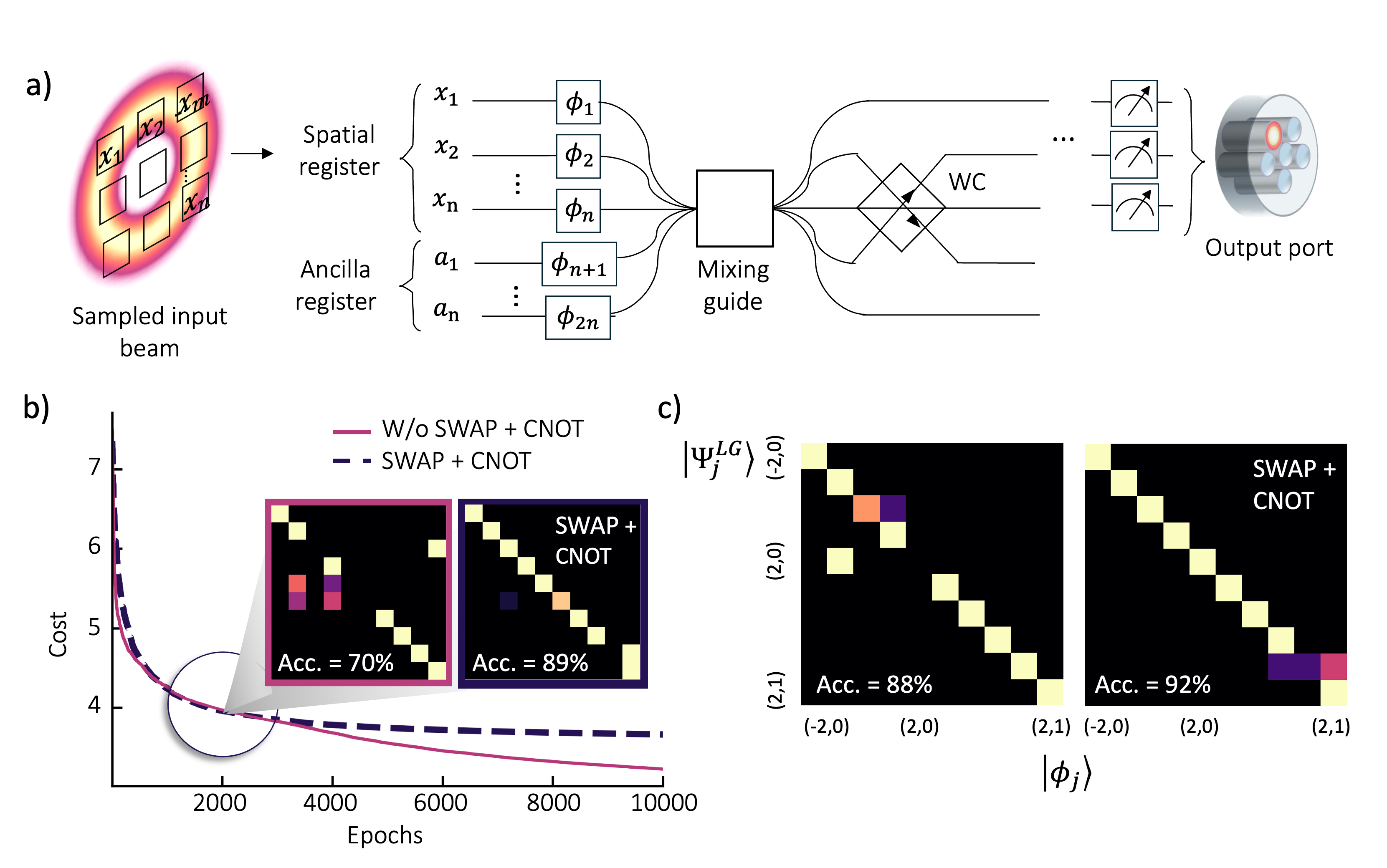}
\caption{\textbf{Circuit level translation  to a PIC-ONN.}  (a) Schematic of the proposed modified optical architecture, implemented using a MZI mesh. The architecture is inspired by the quantum circuit modifications introduced in the QNN. The input beams, corresponding to LG modes, are sampled on an \(n\times n\) spatial grid, with each pixel (\(x_1,\ldots,x_n)\) encoding an intensity and phase value. These pixels are mapped to individual waveguides representing the spatial register. An additional register (\(a_1,\ldots,a_n)\) is initialized in the state (\(|0\rangle\)), corresponding to an unpopulated ancilla register. Each layer of the network comprises trainable phase shifters and star couplers for mode mixing. The QNN-inspired modifications introduce SWAP and CNOT operations, implemented optically using waveguide crossings (WCs). (b) Training loss curves comparing the architectures with and without the SWAP and CNOT operations for 10000 iterations. The accuracy is evaluated at i=2000 iterations, and the corresponding confusion matrices are shown. (c) Confusion matrices and classification accuracies after training for 10000 iterations. All architectures are evaluated on the same set of LG modes used to train the QNN.}
\label{fig:PIC_Results}
\end{figure*}

As optical neural networks (ONNs) increasingly exploit complex light--matter interactions and multiple degrees of freedom, including polarisation, wavelength, and temporal modes, it becomes more challenging to isolate and assess the contribution of each degree of freedom. In a physical ONN, incorporating these additional variables generally requires modifications to the optical architecture, often necessitating the redesign and reconstruction of the network for each configuration. However, additional degrees of freedom can be understood as engineering nontrivial couplings between otherwise independent subsystems.
The ability to flexibly realise these interactions is therefore valuable for designing ONNs that process complex optical states with information distributed across multiple degrees of freedom~\cite{luo2019design,luo2022metasurface}.

Here, we demonstrate how the modularity of qubit circuits allows such couplings to be incorporated with minimal additional circuit complexity, providing a flexible framework for exploring ONN architectures that exploit more intricate optical interactions. Figure~\ref{fig:Entanglement_Results}(a) illustrates an augmented ONN architecture in which entangling and SWAP operations are introduced between successive layers. The primary qubit register encodes the spatial amplitude and phase distributions of the optical field, while ancillary qubits provide additional degrees of freedom that interact with the primary register through these operations. In the optical domain, this is analogous to introducing nonseparable couplings between the spatial structure of light and additional qubit-like degrees of freedom, such as polarisation or a pair of frequency bins~\cite{shen2022nonseparable} or entangling with additional photons.

To achieve this, we let the spatial register encode the input mode $\ket{\Psi_j}_{spa}$, with the ancillary qubit denoted by the subscript $anc$. Following the phase rotations and QFT, the state may be written in the spatial pixel basis as
\begin{align}
\ket{\Psi_j}_{spa} &\mapsto \mathrm{QFT} \left(
\bigotimes_{m=0}^{N} R_z^{(q_m)}(\theta_m) \right) \ket{\Psi_j}_S\ket{a}_{anc} \nonumber\\
&= \sum_{p=0}^{2^N-1} \left[ \phi_{j,p}^{(0)}\ket{p}_S\ket{0}_{anc} + \phi_{j,p}^{(1)}\ket{p}_S\ket{1}_{anc}
\right],
\end{align}
where $\ket{p}_S$ denotes a pixel state represented by a multi-qubit computational-basis state, and $\phi_{j,p}^{(a)}$ is the associated complex amplitude conditioned on the ancillary state $\ket{a}_{anc} \in \{ \ket{0},  \ket{1} \}$.

The CNOT and SWAP operations shown in Fig.~\ref{fig:Entanglement_Results}(a) then introduce a controlled coupling between the ancillary and spatial registers. For a SWAP between the ancilla and $q_0$, followed by a CNOT from the ancilla to $q_1$, the basis-state transformation is
\begin{align}
\ket{x_0,x_1,\mathbf{r}}_{spa}\ket{a}_{anc} \mapsto \ket{a, x_1 \oplus x_0,\mathbf{r}}_{spa}\ket{x_0}_{anc},
\end{align}
where $\mathbf{r}=(x_2,\ldots,x_{N-1})$ denotes the remaining spatial qubits. Thus, the ancillary state conditionally modifies the spatial pixel address, while information initially encoded in the first spatial qubit is transferred to the ancillary register. When these operations are repeated between successive phase and propagation layers, they allow correlations to be distributed across the qubit register.

To demonstrate this capability, we augmented the QNN with an ancillary qubit and introduced entangling operations after each phase-rotation and QFT layer (Fig.~\ref{fig:Entanglement_Results}(a)). We retained the same training epochs, training and test sets, and optimiser used in the earlier simulations settings.

The training losses, shown in Fig. \ref{fig:Entanglement_Results} (b) decrease consistently for the LG, HG, and non-orthogonal mode sets, demonstrating successful trainability of the modified architecture. In comparison with the training procedures of the non-entangled circuits, these cost functions appear to decrease at a less steady rate, but converge to high accuracies at much higher cost values, as is illustrated in the confusion matrices at $i=2000$ for the LG set (Fig. \ref{fig:Entanglement_Results}(c)). A higher accuracy is achieved with entanglement (100\%) than without entanglement (80\%).  The corresponding confusion matrices show classification accuracies of $100\%$ for both the LG (Fig. \ref{fig:Entanglement_Results} (d)) and HG (Fig. \ref{fig:Entanglement_Results} (e)) mode bases, while an accuracy of $88.9\%$ (Fig. \ref{fig:Entanglement_Results} (f)) is achieved for the more challenging non-orthogonal basis. Notably, this performance is obtained without including an activation function for the non-orthogonal modes. We repeated the training, once again, in the presence of moderate $15\%$ noise. The LG (Fig. \ref{fig:Entanglement_Results}(g)) and HG (Fig. \ref{fig:Entanglement_Results}(h)) mode bases achieved classification accuracies of $100\%$ and $97.2\%$, respectively, while the non-orthogonal modes (Fig. \ref{fig:Entanglement_Results}(i)) achieved an accuracy of $100\%$. These results confirm that the entanglement-augmented circuits can be successfully trained to achieve higher classification accuracies even in the presence of noise, and within fewer epochs.

\subsection{Translating the architecture back to a physical network}
Given the learning behaviour and architecture implemented in Fig. \ref{fig:Entanglement_Results}, we translated the QNN into a physical integrated photonic neural network incorporating the proposed architectural modifications, as shown in Fig.\ref{fig:PIC_Results}(a), realised as a PIC-ONN. We investigate the trainability of the physical version and explore whether the benefits of the QNN transfer to the physical version. To show this, we used the LG mode basis as an example, but this can be extended to other basis modes.  In this simulated model, the fields are mapped from freespace to one-dimensional array of fibers as shown in Fig.\ref{fig:PIC_Results}(a). Each mode was sampled at \(n\) spatial pixels, denoted by \(x_n\), with each pixel encoding both amplitude and phase information. This sampling can be performed using multicore fibers (see Supplementary materials). These fiber "pixel" values were then mapped onto individual waveguides within the integrated optical circuit encoding the PIC-ONN. The spatial register in the QNN was defined using \(M=10\) qubits, giving rise to \(2^{10}=1024\) computational basis states. With each waveguide corresponding to a basis state in the spatial register, the PIC-ONN consequently consists of 1024 waveguides. The number of sampled pixels was consequently chosen as \(n=1024\), arranged on a two-dimensional grid to mimic the amplitude-encoding procedure used in the QNN.

The optical network consisted of eight alternating layers of trainable phase shifters and star couplers, with the latter represented by \(1028\times1028\) discrete Fourier transform (DFT) matrices. To establish a one-to-one correspondence between the QNN and PIC-ONN, the number of independent trainable phase shifts was chosen to match the number of rotation angles in the QNN. More information on the construction of these trainable parameters can be found in the Methods section. The spatial register was then extended by introducing an ancillary register, which increased the Hilbert-space dimension from \(2^{10}=1024\) to \(2^{11}=2048\), and subsequently, the number of waveguides. The ancilla was initialised in the state \(|0\rangle\), so initially these waveguides do not receive information about the input, and the same trainable phase-shift and mode-mixing layers were retained. Two additional operations were introduced to reproduce the entanglement-assisted QNN architecture: a SWAP gate between the first spatial qubit, \(q_0\), and the ancilla, followed by a CNOT gate controlled by the ancilla and targeting \(q_1\). In the optical implementation, these operations were represented by waveguide crossings (WCs), which physically route selected pairs of optical modes across one another \cite{Bozkurt2021LinearOptical}.

Both architectures were trained to classify the same set of LG modes (from $l={-2,2}, p=0$) to 8 designated output ports.
The resulting training losses, shown in Fig.\ref{fig:PIC_Results}(b), decrease consistently across the 10000 iteration run, with the modified architecture converging to higher cost values than the original architecture, as reflected in the QNN training procedure. Classification accuracy is evaluated early in the training at \(i=2000\) (Fig. \ref{fig:PIC_Results}(b)) and the confusion matrices illustrate that, compared with the architecture without entangling operations, the inclusion of the SWAP and CNOT operations results in a more rapid convergence in training loss. For our LG dataset, the entanglement-augmented architecture achieves a final classification accuracy of 92\%, compared with 88\% for the architecture without these operations, as seen in Fig.\ref{fig:PIC_Results}(c). These results suggest that the additional mode couplings introduced by the QNN-inspired circuit operations can improve the learning dynamics and classification performance of ONNs as was predicted in the QNN architecture.

The extensions to circuits as shown above, illustrates the benefit of modular control over distinct subsystems, here represented by the spatial and polarisation degrees of freedom. Their joint field profile can support nonseparable, Bell-like—and, with further extension,  GHZ-like—states \cite{ndagano2017creation,shen2022nonseparable}. Such coupled degrees of freedom have already been exploited in optical communication \cite{sit2017high,ndagano2017deterministic}, metrology and detection \cite{cheng2025metrology}, and optical computing \cite{ammendola2026compact,ammendola2025large,cardano2015quantum}. Nonseparable, couplings can also be engineered between internal spatial coordinates of an optical field \cite{aiello2015quantum}, opening a route to more complex mode transformations and classification tasks. The modular circuit architecture consequently provides a flexible platform for exploring multi-degree-of-freedom optical processors at the circuit level.

\section{Discussion and Conclusion}

We introduced a modular and adaptable quantum neural network (QNN) platform for the inverse design of optical neural networks (ONNs), enabling both the emulation of existing optical architectures and the systematic exploration of alternative designs. We demonstrated the versatility of our platform through a structured light classification task and showed that the modular nature of QNNs can be seamlessly translated into meaningful optical architectures. By mapping optical Fourier transforms and phase modulations onto QFTs and trainable $R_z(\theta)$ gates, we implemented a variational quantum classifier for orthogonal and non-orthogonal spatial modes under both ideal and noisy conditions. We validated the optical correspondence using a baseline architecture and subsequently extended it with an ancillary qubit, CNOT and SWAP gates to explore the benefits of coupling additional optical degrees of freedom.

Because both our quantum circuits and physical ONNs operate by alternating between complementary spatial and Fourier representations, the proposed QFT-based model provides a natural quantum analogue of universal Fourier-transform optical neural networks that can learn arbitrary operators (\cite{markowitz2024learning,  huhtanen2015factoring}). Executing the inverse-design loop on quantum hardware could therefore offer a route to extracting circuit parameters that can be transferred directly to a physical optical system, provided that the relevant physical characteristics of the optical propagation and modulation are faithfully included in the model. For example, our 1-D PIC analogue can be transformed into a 2-D D$^2$NN that uses the angular-spectrum method to map between planes efficiently on quantum hardware \cite{cholsuk2024efficient}. Moreover, quantum neural networks have also been proposed to offer advantages for tasks such as state identification and tomography \cite{anshu2024survey}, aligning naturally with the intended use of ONNs for all-optical sensing and signal processing with minimal digital resources \cite{mengu2022all}.\\

The correspondence established here between Fourier-transform ONNs and QFT-based QNNs provides a framework for applying insights from quantum learning theory to the analysis and design of optical neural networks. When implementing the QNN-inspired modifications (SWAP gates and CNOTs) onto the PIC-ONN, classification performance improved, clearly solidifying the QNN as a modular test-bed for the architectural improvement of ONNs. Recent work has highlighted the importance of Fourier-domain representations in quantum learning \cite{wakeham2024inference,belis2026spectral}. These ideas are particularly relevant to structured optical fields, whose classification can depend on global spatial features, symmetries and correlations across the field. By connecting these properties to their spectral representations, the framework could help explain which features an optical architecture can learn and guide the choice of mode-mixing operations and trainable phase layers. Its value therefore extends beyond establishing a computational analogue: it offers a route to studying the expressive capacity and learning behaviour of ONNs through quantum learning theory, while retaining their physical optical structure.

We did not directly assess the cost of amplitude encoding, allowing us to isolate the contribution of the trainable circuits from state preparation. This omission was considered when comparing the computational costs of our framework with those of classical Fourier-optical models, for which a training complexity of $O(N^2\log N)$ has been reported \cite{bart2026efficient}, focusing on the physical propagation through the layers of the network. In the quantum model, each QFT can be implemented with $O((\log N)^2)$ gates, although this does not establish the overall training complexity, which also depends on amplitude encoding, phase-gate implementation, measurement and optimisation. One possible route to reducing the amplitude-encoding cost, should it be a problem, is to exploit the spatial symmetries and algebraic structure of the optical modes. In particular, HG and LG modes are solutions of the paraxial wave equation whose transverse profiles can be mapped onto eigenfunctions of the two-dimensional isotropic harmonic oscillator, with ladder operators connecting modes within their respective families \cite{vanvalkenburgh2008laguerre}. These relationships could guide the development of more efficient state-preparation schemes on quantum devices, a possibility we leave for future investigation.

A further direction is to investigate gradient-based optimisation methods, such as wavefront matching, which can substantially reduce training times in classical optical simulations. These methods require efficient forward and backward propagation to evaluate gradients and update the physical parameters of the system. Quantum gradient-estimation and optimisation methods may become particularly attractive in the fault-tolerant regime, where gradients could be evaluated directly through suitably designed quantum circuits rather than relying solely on variational optimisation \cite{rebentrost2019quantum}. Combined with accurate quantum implementations of optical field propagation \cite{cholsuk2024efficient}, this approach could enable faster and more robust inverse-design methods for future ONNs on fault-tolerant quantum hardware.

\section{Methods}

\label{sec:Encoding method}
\subsection{Mapping fields onto input (feature) and output (label) qubit states}
Figure \ref{fig:VQA} (a) illustrates the mapping from the field description to qubit representation. The structured light fields that will be considered here have position dependent field amplitudes and phase:
\begin{equation}
   \langle \bar{r} | \Psi_j \rangle = f_{j}(\bar{r}) \times \exp \left( i \Theta_{j}(\bar{r}) \right)
\end{equation}
characterised by a real valued position ($\bar{r}$) dependent field amplitude $f_j(\bar{r})$ and position dependent phase $\Theta_j(\bar{r})$, uniquely determining the complex fields.
Because the simulation device is qubit-based, the position dependent field amplitudes and phases are mapped to 1 dimensional state vectors. This is done by discretizing the position space $\bar{r} \in \mathbb{R}^2 \rightarrow r_k$  for $k\in \mathbb{Z}^{+}$  so that the structured light states are now d-dimensional vectors $\ket{\Psi_j}$ on  $\mathbb{C}^{d=N^2}$. For example, in Fig. \ref{fig:VQA} (a), a typical field is mapped onto a discrete grid that has a resolution of $N \times N$ pixels to a one dimensional vector that has $d = N^2$ pixels. We employ amplitude encoding as we want to map the optical experiment one-to-one with the circuit, so the required number of qubits therefore becomes $M=(\log_2 d)$, or equivalently, the grid sizes are $N\times N \equiv 2^{M/2} \times 2^{M/2}$. Thus, each mode on the d-dimensional qubit space can be approximated as

\begin{equation}
\ket{\Psi_j} \propto \sum_{k=0}^{d-1} f_j(\bar{r}_k) \exp \left(i \Theta_j(\bar{r}_k) \right) \ket{k},
\end{equation}

where $\ket{k}$ labels the pixel index in the discrete representation of the state (equivalently mapping into the $\mathcal{H}_{d}$ Hilbert space that is spanned by the qubits. Therefore, the real valued amplitude and phase of each pixel of the input spatial mode is represented directly as the complex coefficients of the computational basis formed by the $Q = \text{log}_2(d)$ qubits. Similarly, the labels which are the target output ($\ket{\Phi_j}$) states of the circuit are also mapped onto the qubits via amplitude encoding in the same fashion.

For this demonstration we will use one hot encoding for the output states, i.e. $\ket{\Phi_j} \rightarrow \ket{j}$.  Specifically, we assign each output label mode to a unique computational (logical) basis state on an $Q$-qubit register,
\begin{equation}
\ket{\Phi_j} \equiv \ket{x^{(j)}_1 x^{(j)}_2 \cdots x^{(j)}_n} \equiv \ket{j},
\end{equation}
where the binary string composed from the binary values $x_n^{(j)} \in \{0 , 1\}$, maps onto integer, $j$, that label the logical basis elements. This defines a disjoint set of ``output bins" in Hilbert space that the model learns to populate for each input feature, mirroring the ONN where the outputs are a specific neighborhood of positions (for D2NN) or a fiber specific output port (PIC-ONN).

\subsection{Data preparation}
\label{sec:data prep}
Before training the circuit we first prepared sets of spatial modes comprising of orthogonal Laguerre-Gaussian modes (LG), orthogonal Hermite-Gaussian (HG) modes and non-orthogonal fields formed from coherent superposition of LG modes as illustrated in Fig \ref{fig:modepreptraining}(a)-(d). Each complex field was sampled on a 32$\times$32 spatial grid flattened to $d=$ 1024 = $2^{10}$ dimensional vector. Following normalisation, the complex field amplitude were mapped directly on the computational basis of a $Q=$ 10 qubit register as described in Sec IC. For a circuit configuration requiring an ancillary qubit, the total register size was increased to $Q=$ 11.

To test the framework across mode families  with different transverse symmetries, we considered LG and HG, defined in cylindrical $\vec{r}=(r,\phi,z=0)$ and Cartesian $\vec{r}=(x,y,z=0)$ coordinates, respectively,
\begin{align}
\label{mode:eqs}
\text{LG}_{p}^{\ell}( \bar{r}) \propto&
    \left( \frac{\sqrt{2}r}{w}\right)^{|\ell|}
    L_p^{|\ell|}  \left( \frac{\sqrt{2}r^2}{w^2}\right)\exp(i\ell\phi) \exp\left(-\frac{r^2}{w^2}\right),  \\
    \text{HG}_{mn}(\bar{r}) \propto&
    H_m\left( \frac{ \sqrt{2}x}{w}\right)
    \label{mode:eqs2}
H_n\left(\frac{\sqrt{2} y}{w} \right) \exp\left(-\frac{r^2}{w^2} \right).
\end{align}
The LG modes are indexed by the azimuthal and radial indices $(l,p)$ whereas the HG modes are indexed by Cartesian mode orders $(m,n)$. In both mode families, the beam-width parameter $w$ sets the transverse spatial scale of the field. The specific mode indices used in each dataset are provided in the Supp. info. In addition to these orthogonal mode families, we introduced a more demanding set of non-orthogonal fields constructed as coherent superposition of LG basis modes,

\begin{equation}
\label{eq:main_nonorthogonal}
\ket{\Psi_j} = \sum_{\ell,p}  c_{\ell, p} \text{LG}^{\ell}_p.
\end{equation}
The coefficients were chosen following the procedure of Ref \cite{agnew2014discriminating}, which allows a set of states  with controlled pairwise overlap to be constructed from an arbitrary  orthonormal basis. For states considered here, the overlap is controlled  through a parameter $\theta$,
\begin{equation}
\label{eq:main_ov}
    \braket{\Psi_i|\Psi_j} = \frac{d\cos^2\theta - 1}{d-1}, \; \; i\neq j,
\end{equation}
where \(d\) is the number of states in the constructed set, or,
equivalently, the dimension of the orthonormal subspace used in the
construction. We set \(\theta=45^\circ\) in all simulations. The complete construction of these states is provided in Supplementary info.

All the fields were sampled with transverse spacing of $dx= dy = 8\mu m$, with $w=1$, chosen to be 20\% of the grid size. The computational window for each mode family was chosen sufficiently large to avoid truncation of the highest-order  modes while retaining adequate spatial resolution. Specifically, the grid was selected such that 98 $\%$ of the field energy was contained within computational window. Further details of the grid scaling and mode-order criteria are given in the Supp. info. Using these conditions the LG, HG and non-orthogonal datasets contained 10, 9 and 9 modes, respectively. In each case we also introduced noise by adding random noise to the field amplitude mimicking realistic conditions such as, shot noise, partially incoherent and uncorrelated noise in the source.

\subsection{Circuit composition}
\label{sec:circuit composition}
We implemented our circuits in Qiskit v2.5.1 using $M=10$ qubits and $L=8$ variational layers. The input fields were mapped into the circuit using using amplitude encoding. In the present implementation, each complex field vector was encoded as an initial quantum state using Qiskit's \texttt{initialize} instruction. This permits direct preparation of the
desired input states in simulation, allowing us to study the trainability
of the variational circuit independently of a hardware-optimised
state-preparation strategy. However, \texttt{initialize} must ultimately
be decomposed into elementary gates for execution on quantum hardware;
the resulting depth and gate count may be substantial for generic input
states. Developing an efficient mode-specific encoding circuit is
therefore an important direction for hardware implementation.

Each input state was evolved through $L\;=8$ layers, $D_1,\ldots,D_8$, each consisting  of an independent $R_z(\theta)$  rotation gates applied to every qubit, followed a QFT acting on the full register.These phase-modulation and QFT operations emulate successive transformations of the optical field through a PIC-ONN or and D2NN module that the circuit is mapping. Since each layer contains one trainable parameter per qubit, our $Q=10$ qubit, $L=8$ layer circuit contains $QL=80$ variational parameters. Hardware specific decomposition and transpilation of the QFT and state-preparation circuits were not considered in the present simulations so that our implementation is agnostic to the hardware it is implemented on.

The rotation gates used here
constructed using single-qubit $Z$-rotations,
\begin{equation}
R_z(\theta) = e^{-i\theta\sigma_z/2} = \begin{pmatrix}
e^{-i\theta/2} & 0\\
0 & e^{i\theta/2}
\end{pmatrix}.
\end{equation}
These rotations can be supplemented by controlled-phase operations to further enhance the network or more closely reproduce the corresponding physical system. In this work, however, we initially restrict the phase layers to single-qubit rotation gates. We later introduce two-qubit gates and isolate their effects to demonstrate how our approach can be used to test and compare different network architectures.

The circuit hyperparameter are shown in Table \ref{tab:hyperparams} for the basis modes that we experimented with.

\begin{table}[h!]
\centering
\caption{Hyperparameters used for the classification of LG, HG, and non-orthogonal mode families.}
\label{tab:hyperparams}
\begin{tabular}{l c c c c}
\hline
\textbf{Parameter} & \textbf{LG} & \textbf{HG} & \textbf{Non-orth.} & \textbf{Entanglement} \\
\hline
Qubits                & 10  & 10  & 10  & 11 \\
Layers                & 8   & 8   & 8   & 8  \\
Modes                 & 10 & 9 & 9 & --- \\
Training parameters   & 80  & 80  & 80  & 88 \\
Samples per mode ($n$)& 12  & 16 & 12  & -- \\
\hline
   & \multicolumn{4}{c}{} \\
\hline
\end{tabular}
\footnotesize{For entanglement, the number of modes and sample size remains the same as in each respective non-entangled case.}
\end{table}

\subsection{Training}

We trained the quantum network using a hybrid quantum--classical optimisation procedure. At each iteration, the parametrised circuit was evaluated for an input state $\ket{\Psi_j}$ to obtain the output probability distribution $p_{jk}\equiv p_{jk}(\bar{\theta})$. The circuit parameters were updated using the COBYLA optimiser, where each training run was performed for $10 000$ epochs using the COBYLA optimiser implemented in Python.
In each iteration, the output probabilities were used to evaluate the cost function defined in Eq.~\eqref{eq:loss}. Specifically, the probability associated with target output state $\ket{\Phi_k}$ is given by the squared overlap between the measured output state and the target state,
\begin{equation}
p_{jk}=\left|\langle \Phi_k|\Phi_j(\bar{\theta})\rangle\right|^2,
\end{equation}
where
\begin{equation}
\ket{\Phi_j(\bar{\theta})}=\hat{T}(\bar{\theta})\ket{\Psi_j}.
\end{equation}
Because the circuit outputs counts, each circuit output distribution was normalised ($p_{jk}:=  p_{jk} / \sum_{k} p_{jk}$). Because we used one-hot encoding for the labels, each target output state mapped onto a logical basis state in the multi-qubit Hilbert space, i.e. $\ket{k} \equiv \ket{\Phi_k} \in \mathcal{H}_{2^Q}$ where $Q$ is the number of qubits.

Unless stated otherwise, the two tests where our circuits configurations where synthesized with and without entanglement, were trained using the same optimisation procedure and and number of epochs. All the parameters used during training are summarised in Table~I.

The complete pseudo codes for each implementations is shown in the Supplementary material.

\subsection{Constructing the circuit-informed PIC-ONN}

The phase shifts applied across the waveguides were not independently parameterised, but instead determined by linear combinations of the same ten trainable angles. This ensures that the optical phase modulation is mathematically equivalent to applying individual \(R_Z\) rotations to the corresponding qubits. The phase shift associated with waveguide \(j\) is therefore given by

\begin{equation}
\phi_j=\sum_{k=0}^{9}\theta_k
\left(b_k-\frac{1}{2}\right),
\end{equation}

where \(b_k\in{0,1}\) denotes the \(k\)-th bit of the computational-basis state associated with waveguide \(j\), and \(\theta_k\) is the trainable parameter corresponding to the \(R_Z\) rotation applied to qubit \(k\). The resulting phase shifts are therefore correlated across the waveguides, rather than independently optimised.

\section*{Data availability}
The data in this study can be made available upon request. All the figures and plots encapsulate the key data needed to replicate this study.

\section*{Code availability}
The code generated in this study can be found at https://github.com/ni-kitty/Inverse-Design-QNN-ONN/tree/main.

\bibliography{ref}

@Article{perez2018first,
  author    = {Perez-Garcia, Benjamin and Hernandez-Aranda, Raul I and Forbes, Andrew and Konrad, Thomas},
  title     = {The first iteration of Grover's algorithm using classical light with orbital angular momentum},
  number    = {16},
  pages     = {1942--1948},
  volume    = {65},
  journal   = {Journal of Modern Optics},
  publisher = {Taylor \& Francis},
  year      = {2018},
}

@Book{bishop2006pattern,
  author    = {Bishop, Christopher M.},
  title     = {Pattern Recognition and Machine Learning},
  series    = {Information Science and Statistics},
  publisher = {Springer},
  address   = {New York, NY, USA},
  year      = {2006},
  isbn      = {978-0-387-31073-2},
  doi       = {10.1007/978-0-387-45528-0},
}

@Article{zhu2019training,
  author    = {Zhu, Dawid and Linke, Norbert M. and Benedetti, Marcello and Landsman, Kevin A. and Nguyen, Nhung H. and Alderete, Carlos H. and Perdomo-Ortiz, Alejandro and Korda, Nathan and Garfoot, A. and Brecque, C. and Egan, L. and Perdomo, Oscar and Monroe, Christopher},
  title     = {Training of Quantum Circuits on a Hybrid Quantum Computer},
  number    = {10},
  pages     = {eaaw9918},
  volume    = {5},
  journal   = {Science Advances},
  publisher = {American Association for the Advancement of Science},
  year      = {2019},
  doi       = {10.1126/sciadv.aaw9918},
}

@Article{arthur2022hybrid,
  author    = {Arthur, Davis and Date, Prasanna},
  title     = {A Hybrid Quantum-Classical Neural Network Architecture for Binary Classification},
  journal   = {arXiv preprint arXiv:2201.01820},
  year      = {2022},
  doi       = {10.48550/arXiv.2201.01820},
  url       = {https://arxiv.org/abs/2201.01820},
}

@article{shen2024multiplane,
  title={Multiplane quantitative phase imaging using a wavelength-multiplexed diffractive optical processor},
  author={Shen, Che-Yung and Li, Jingxi and Li, Yuhang and Gan, Tianyi and Bai, Langxing and Jarrahi, Mona and Ozcan, Aydogan},
  journal={Advanced Photonics},
  volume={6},
  number={5},
  pages={056003--056003},
  year={2024},
  publisher={Society of Photo-Optical Instrumentation Engineers}
}

@article{shen2023multispectral,
  title={Multispectral quantitative phase imaging using a diffractive optical network},
  author={Shen, Che-Yung and Li, Jingxi and Mengu, Deniz and Ozcan, Aydogan},
  journal={Advanced Intelligent Systems},
  volume={5},
  number={11},
  pages={2300300},
  year={2023},
  publisher={Wiley Online Library}
}

@article{agnew2014discriminating,
  title={Discriminating single-photon states unambiguously in high dimensions},
  author={Agnew, Megan and Bolduc, Eliot and Resch, Kevin J and Franke-Arnold, Sonja and Leach, Jonathan},
  journal={Physical Review Letters},
  volume={113},
  number={2},
  pages={020501},
  year={2014},
  publisher={APS}
}

@article{mengu2022all,
  title={All-optical phase recovery: diffractive computing for quantitative phase imaging},
  author={Mengu, Deniz and Ozcan, Aydogan},
  journal={Advanced Optical Materials},
  volume={10},
  number={15},
  pages={2200281},
  year={2022},
  publisher={Wiley Online Library}
}

@Article{nape2023quantum,
  author    = {Nape, Isaac and Sephton, Bereneice and Ornelas, Pedro and Moodley, Chane and Forbes, Andrew},
  title     = {Quantum structured light in high dimensions},
  number    = {5},
  volume    = {8},
  journal   = {APL Photonics},
  publisher = {AIP Publishing},
  year      = {2023},
}

@Article{mirhosseini2015high,
  author    = {Mirhosseini, Mohammad and Maga{\~n}a-Loaiza, Omar S and O’Sullivan, Malcolm N and Rodenburg, Brandon and Malik, Mehul and Lavery, Martin PJ and Padgett, Miles J and Gauthier, Daniel J and Boyd, Robert W},
  title     = {High-dimensional quantum cryptography with twisted light},
  number    = {3},
  pages     = {033033},
  volume    = {17},
  journal   = {New Journal of Physics},
  publisher = {IOP Publishing},
  year      = {2015},
}

@Article{forbes2021structured,
  author    = {Forbes, Andrew and de Oliveira, Michael and Dennis, Mark R},
  title     = {Structured light},
  number    = {4},
  pages     = {253--262},
  volume    = {15},
  journal   = {Nature Photonics},
  publisher = {Nature Publishing Group UK London},
  year      = {2021},
}

@article{kupianskyi2023high,
  title={High-dimensional spatial mode sorting and optical circuit design using multi-plane light conversion},
  author={Kupianskyi, Hlib and Horsley, Simon AR and Phillips, David B},
  journal={APL Photonics},
  volume={8},
  number={2},
  year={2023},
  publisher={AIP Publishing}
}

@article{ndagano2017deterministic,
  title={A deterministic detector for vector vortex states},
  author={Ndagano, Bienvenu and Nape, Isaac and Perez-Garcia, Benjamin and Scholes, Stirling and Hernandez-Aranda, Raul I and Konrad, Thomas and Lavery, Martin PJ and Forbes, Andrew},
  journal={Scientific reports},
  volume={7},
  number={1},
  pages={13882},
  year={2017},
  publisher={Nature Publishing Group UK London}
}

@article{koni2024emulating,
  title={Emulating quantum computing with optical matrix multiplication},
  author={Koni, Mwezi and Bezuidenhout, Hadrian and Nape, Isaac},
  journal={APL Photonics},
  volume={9},
  number={10},
  year={2024},
  publisher={AIP Publishing}
}

@article{li2021all,
  title={All-optical image identification with programmable matrix transformation},
  author={Li, Shikang and Ni, Baohua and Feng, Xue and Cui, Kaiyu and Liu, Fang and Zhang, Wei and Huang, Yidong},
  journal={Optics Express},
  volume={29},
  number={17},
  pages={26474--26485},
  year={2021},
  publisher={Optical Society of America}
}

@article{luo2022metasurface,
  title={Metasurface-enabled on-chip multiplexed diffractive neural networks in the visible},
  author={Luo, Xuhao and Hu, Yueqiang and Ou, Xiangnian and Li, Xin and Lai, Jiajie and Liu, Na and Cheng, Xinbin and Pan, Anlian and Duan, Huigao},
  journal={Light: Science \& Applications},
  volume={11},
  number={1},
  pages={158},
  year={2022},
  publisher={Nature Publishing Group UK London}
}

@article{wang2024polarization,
  title={Polarization and Orbital Angular Momentum Encoded Quantum Toffoli Gate Enabled by Diffractive Neural Networks},
  author={Wang, Qianke and Lyu, Dawei and Liu, Jun and Wang, Jian},
  journal={Physical Review Letters},
  volume={133},
  number={14},
  pages={140601},
  year={2024},
  publisher={APS}
}

@article{markowitz2024learning,
  title={Learning arbitrary complex matrices by interlacing amplitude and phase masks with fixed unitary operations},
  author={Markowitz, Matthew and Zelaya, Kevin and Miri, Mohammad-Ali},
  journal={Physical Review A},
  volume={110},
  number={3},
  pages={033501},
  year={2024},
  publisher={APS}
}

@article{huhtanen2015factoring,
  title={Factoring matrices into the product of circulant and diagonal matrices},
  author={Huhtanen, Marko and Per{\"a}m{\"a}ki, Allan},
  journal={Journal of Fourier Analysis and Applications},
  volume={21},
  pages={1018--1033},
  year={2015},
  publisher={Springer}
}

@article{vanvalkenburgh2008laguerre,
  title={Laguerre--Gaussian modes and the Wigner transform},
  author={VanValkenburgh, Michael},
  journal={Journal of modern optics},
  volume={55},
  number={21},
  pages={3537--3549},
  year={2008},
  publisher={Taylor \& Francis}
}

@article{bart2026efficient,
  title={Efficient training for optical computing},
  author={Bart, Manon P and Sparks, Nick and Glasser, Ryan T},
  journal={Machine Learning: Science and Technology},
  volume={7},
  number={2},
  pages={025053},
  year={2026},
  publisher={IOP Publishing}
}

@article{sun2023review,
  title={Review of diffractive deep neural networks},
  author={Sun, Yichen and Dong, Mingli and Yu, Mingxin and Liu, Xiaolin and Zhu, Lianqing},
  journal={Journal of the Optical Society of America B},
  volume={40},
  number={11},
  pages={2951--2961},
  year={2023},
  publisher={Optica Publishing Group}
}

@article{rebentrost2019quantum,
  title={Quantum gradient descent and Newton’s method for constrained polynomial optimization},
  author={Rebentrost, Patrick and Schuld, Maria and Wossnig, Leonard and Petruccione, Francesco and Lloyd, Seth},
  journal={New Journal of Physics},
  volume={21},
  number={7},
  pages={073023},
  year={2019},
  publisher={IOP Publishing}
}

@Article{wang2012terabit,
  author    = {Wang, Jian and Yang, Jeng-Yuan and Fazal, Irfan M and Ahmed, Nisar and Yan, Yan and Huang, Hao and Ren, Yongxiong and Yue, Yang and Dolinar, Samuel and Tur, Moshe and others},
  title     = {Terabit free-space data transmission employing orbital angular momentum multiplexing},
  number    = {7},
  pages     = {488--496},
  volume    = {6},
  journal   = {Nature photonics},
  publisher = {Nature Publishing Group},
  year      = {2012},
}

@article{shen2022nonseparable,
  title={Nonseparable states of light: from quantum to classical},
  author={Shen, Yijie and Rosales-Guzm{\'a}n, Carmelo},
  journal={Laser \& Photonics Reviews},
  volume={16},
  number={7},
  pages={2100533},
  year={2022},
  publisher={Wiley Online Library}
}

@article{aiello2015quantum,
  title={Quantum- like nonseparable structures in optical beams},
  author={Aiello, Andrea and T{\"o}ppel, Falk and Marquardt, Christoph and Giacobino, Elisabeth and Leuchs, Gerd},
  journal={New Journal of Physics},
  volume={17},
  number={4},
  pages={043024},
  year={2015},
  publisher={IOP Publishing}
}

@article{wang2025perturbation,
  title={Perturbation-resilient integer arithmetic using optical skyrmions},
  author={Wang, An Aloysius and Ma, Yifei and Zhang, Yunqi and Zhao, Zimo and Cai, Yuxi and Qiu, Xuke and Dong, Bowei and He, Chao},
  journal={Nature Photonics},
  pages={1--9},
  year={2025},
  publisher={Nature Publishing Group UK London}
}

@inproceedings{shor1994algorithms,
  title={Algorithms for quantum computation: discrete logarithms and factoring},
  author={Shor, Peter W},
  booktitle={Proceedings 35th annual symposium on foundations of computer science},
  pages={124--134},
  year={1994},
  organization={Ieee}
}

@article{cholsuk2024efficient,
  title={Efficient light propagation algorithm using quantum computers},
  author={Cholsuk, Chanaprom and Davani, Siavash and Conlon, Lorc{\'a}n O and Vogl, Tobias and Eilenberger, Falk},
  journal={Physica Scripta},
  volume={99},
  number={4},
  pages={045110},
  year={2024},
  publisher={IOP Publishing}
}

@article{harrow2009quantum,
  title={Quantum algorithm for linear systems of equations},
  author={Harrow, Aram W and Hassidim, Avinatan and Lloyd, Seth},
  journal={Physical review letters},
  volume={103},
  number={15},
  pages={150502},
  year={2009},
  publisher={APS}
}

@article{biamonte2017quantum,
  title={Quantum machine learning},
  author={Biamonte, Jacob and Wittek, Peter and Pancotti, Nicola and Rebentrost, Patrick and Wiebe, Nathan and Lloyd, Seth},
  journal={Nature},
  volume={549},
  number={7671},
  pages={195--202},
  year={2017},
  publisher={Nature Publishing Group UK London}
}

@article{wiebe2012quantum,
  title={Quantum algorithm for data fitting},
  author={Wiebe, Nathan and Braun, Daniel and Lloyd, Seth},
  journal={Physical review letters},
  volume={109},
  number={5},
  pages={050505},
  year={2012},
  publisher={APS}
}

@article{lib2024resource,
  title={Resource-efficient photonic quantum computation with high-dimensional cluster states},
  author={Lib, Ohad and Bromberg, Yaron},
  journal={Nature Photonics},
  volume={18},
  number={11},
  pages={1218--1224},
  year={2024},
  publisher={Nature Publishing Group UK London}
}

@article{huang2021all,
  title={All-optical signal processing of vortex beams with diffractive deep neural networks},
  author={Huang, Zebin and Wang, Peipei and Liu, Junmin and Xiong, Wenjie and He, Yanliang and Xiao, Jiangnan and Ye, Huapeng and Li, Ying and Chen, Shuqing and Fan, Dianyuan},
  journal={Physical Review Applied},
  volume={15},
  number={1},
  pages={014037},
  year={2021},
  publisher={APS}
}

@article{wang2024ultrahigh,
  title={Ultrahigh-fidelity spatial mode quantum gates in high-dimensional space by diffractive deep neural networks},
  author={Wang, Qianke and Liu, Jun and Lyu, Dawei and Wang, Jian},
  journal={Light: Science \& Applications},
  volume={13},
  number={1},
  pages={10},
  year={2024},
  publisher={Nature Publishing Group UK London}
}

@article{cardano2015quantum,
  title={Quantum walks and wavepacket dynamics on a lattice with twisted photons},
  author={Cardano, Filippo and Massa, Francesco and Qassim, Hammam and Karimi, Ebrahim and Slussarenko, Sergei and Paparo, Domenico and de Lisio, Corrado and Sciarrino, Fabio and Santamato, Enrico and Boyd, Robert W and others},
  journal={Science advances},
  volume={1},
  number={2},
  pages={e1500087},
  year={2015},
  publisher={American Association for the Advancement of Science}
}

@article{wang2021diffractive,
  title={Diffractive deep neural network for optical orbital angular momentum multiplexing and demultiplexing},
  author={Wang, Peipei and Xiong, Wenjie and Huang, Zebin and He, Yanliang and Liu, Junmin and Ye, Huapeng and Xiao, Jiangnan and Li, Ying and Fan, Dianyuan and Chen, Shuqing},
  journal={IEEE Journal of Selected Topics in Quantum Electronics},
  volume={28},
  number={4: Mach. Learn. in Photon. Commun. and Meas. Syst.},
  pages={1--11},
  year={2021},
  publisher={IEEE}
}

@article{brandt2020high,
  title={High-dimensional quantum gates using full-field spatial modes of photons},
  author={Brandt, Florian and Hiekkam{\"a}ki, Markus and Bouchard, Fr{\'e}d{\'e}ric and Huber, Marcus and Fickler, Robert},
  journal={Optica},
  volume={7},
  number={2},
  pages={98--107},
  year={2020},
  publisher={Optica Publishing Group}
}

@article{belis2026spectral,
  title         = {Spectral methods: crucial for machine learning, natural for quantum computers?},
  author        = {Belis, Vasilis and Bowles, Joseph and Gupta, Rishabh and Peters, Evan and Schuld, Maria},
  journal       = {arXiv preprint arXiv:2603.24654},
  year          = {2026},
  eprint        = {2603.24654},
  archivePrefix = {arXiv},
  primaryClass  = {quant-ph},
  doi           = {10.48550/arXiv.2603.24654}
}

@article{wakeham2024inference,
  title         = {Inference, interference and invariance: How the {Q}uantum {F}ourier {T}ransform can help to learn from data},
  author        = {Wakeham, David and Schuld, Maria},
  journal       = {arXiv preprint arXiv:2409.00172},
  year          = {2024},
  eprint        = {2409.00172},
  archivePrefix = {arXiv},
  primaryClass  = {quant-ph},
  doi           = {10.48550/arXiv.2409.00172}
}

@article{luo2019design,
  title={Design of task-specific optical systems using broadband diffractive neural networks},
  author={Luo, Yi and Mengu, Deniz and Yardimci, Nezih T and Rivenson, Yair and Veli, Muhammed and Jarrahi, Mona and Ozcan, Aydogan},
  journal={Light: Science \& Applications},
  volume={8},
  number={1},
  pages={112},
  year={2019},
  publisher={Nature Publishing Group UK London}
}

@article{sit2017high,
  title={High-dimensional intracity quantum cryptography with structured photons},
  author={Sit, Alicia and Bouchard, Fr{\'e}d{\'e}ric and Fickler, Robert and Gagnon-Bischoff, J{\'e}r{\'e}mie and Larocque, Hugo and Heshami, Khabat and Elser, Dominique and Peuntinger, Christian and G{\"u}nthner, Kevin and Heim, Bettina and others},
  journal={Optica},
  volume={4},
  number={9},
  pages={1006--1010},
  year={2017},
  publisher={Optical Society of America}
}

@article{ammendola2025large,
  title={Large-scale free-space photonic circuits in two dimensions},
  author={Ammendola, Maria Gorizia and Di Colandrea, Francesco and Marrucci, Lorenzo and Cardano, Filippo},
  journal={Advanced Photonics},
  volume={7},
  number={1},
  pages={016006--016006},
  year={2025},
  publisher={Society of Photo-Optical Instrumentation Engineers}
}

@article{ammendola2026compact,
  title={Compact and programmable large-scale optical processor in free space},
  author={Ammendola, Maria Gorizia and Dehghan, Nazanin and Scarfe, Lukas and D’Errico, Alessio and Di Colandrea, Francesco and Karimi, Ebrahim and Cardano, Filippo},
  journal={Light: Science \& Applications},
  volume={15},
  number={1},
  pages={179},
  year={2026},
  publisher={Nature Publishing Group UK London}
}

@article{ndagano2017creation,
  title={Creation and detection of vector vortex modes for classical and quantum communication},
  author={Ndagano, Bienvenu and Nape, Isaac and Cox, Mitchell A and Rosales-Guzman, Carmelo and Forbes, Andrew},
  journal={Journal of Lightwave Technology},
  volume={36},
  number={2},
  pages={292--301},
  year={2017},
  publisher={IEEE}
}

@article{cheng2025metrology,
  title={Metrology with a twist: probing and sensing with vortex light},
  author={Cheng, Mingjian and Jiang, Wenjie and Guo, Lixin and Li, Jiangting and Forbes, Andrew},
  journal={Light: Science \& Applications},
  volume={14},
  number={1},
  pages={4},
  year={2025},
  publisher={Nature Publishing Group UK London}
}

@article{mengu2019analysis,
  title={Analysis of diffractive optical neural networks and their integration with electronic neural networks},
  author={Mengu, Deniz and Luo, Yi and Rivenson, Yair and Ozcan, Aydogan},
  journal={IEEE Journal of Selected Topics in Quantum Electronics},
  volume={26},
  number={1},
  pages={1--14},
  year={2019},
  publisher={IEEE}
}

@article{zhu2022space,
  title={Space-efficient optical computing with an integrated chip diffractive neural network},
  author={Zhu, HH and Zou, Jun and Zhang, Hengyi and Shi, YZ and Luo, SB and Wang, N and Cai, H and Wan, LX and Wang, Bo and Jiang, XD and others},
  journal={Nature communications},
  volume={13},
  number={1},
  pages={1044},
  year={2022},
  publisher={Nature Publishing Group UK London}
}

@article{Bozkurt2021LinearOptical,
  author  = {Bozkurt, Alkim B. and Kocaman, Serdar},
  title   = {Linear optical deterministic and reconfigurable {SWAP} gate},
  journal = {Quantum Information Processing},
  year    = {2021},
  volume  = {20},
  number  = {9},
  pages   = {299},
  doi     = {10.1007/s11128-021-03205-x},
  url     = {https://doi.org/10.1007/s11128-021-03205-x}
}

@article{markowitz2025photonic,
  title={Photonic interlacing architectures for learning discrete linear unitaries},
  author={Markowitz, M and Miri, M-A and Ovchinnikov, A and Zelaya, K},
  journal={Physical Review Research},
  volume={7},
  number={3},
  pages={033205},
  year={2025},
  publisher={APS}
}

@article{anshu2024survey,
  title={A survey on the complexity of learning quantum states},
  author={Anshu, Anurag and Arunachalam, Srinivasan},
  journal={Nature Reviews Physics},
  volume={6},
  number={1},
  pages={59--69},
  year={2024},
  publisher={Nature Publishing Group UK London}
}

@article{Ashtiani2022OnChipPhotonicDNN,
  author  = {Ashtiani, Farshid and Geers, Alexander J. and Aflatouni, Firooz},
  title   = {An on-chip photonic deep neural network for image classification},
  journal = {Nature},
  volume  = {606},
  number  = {7914},
  pages   = {501--506},
  year    = {2022},
  month   = jun,
  doi     = {10.1038/s41586-022-04714-0},
  url     = {https://doi.org/10.1038/s41586-022-04714-0}
}

@article{Zhang2021OpticalNeuralChip,
  author  = {Zhang, H. and Gu, M. and Jiang, X. D. and Thompson, J. and Cai, H. and Paesani, S. and Santagati, R. and Laing, A. and Zhang, Y. and Yung, M. H. and Shi, Y. Z. and Muhammad, F. K. and Lo, G. Q. and Luo, X. S. and Dong, B. and Kwong, D. L. and Kwek, L. C. and Liu, A. Q.},
  title   = {An optical neural chip for implementing complex-valued neural network},
  journal = {Nature Communications},
  volume  = {12},
  number  = {1},
  pages   = {457},
  year    = {2021},
  month   = jan,
  doi     = {10.1038/s41467-020-20719-7},
  url     = {https://doi.org/10.1038/s41467-020-20719-7}
}

@Article{butow2023photonic,
  author    = {B{\"u}tow, Johannes and Sharma, Varun and Brandm{\"u}ller, Dorian and Eismann, J{\"o}rg S. and Banzer, Peter},
  title     = {Photonic Integrated Processor for Structured Light Detection and Distinction},
  journal   = {Communications Physics},
  volume    = {6},
  number    = {1},
  pages     = {369},
  year      = {2023},
  doi       = {10.1038/s42005-023-01489-2},
  url       = {https://doi.org/10.1038/s42005-023-01489-2},
}

@article{forbes2025progress,
  title={Progress in quantum structured light},
  author={Forbes, Andrew and Nothlawala, Fazilah and Vall{\'e}s, Adam},
  journal={Nature Photonics},
  volume={19},
  number={12},
  pages={1291--1300},
  year={2025},
  publisher={Nature Publishing Group UK, London}
}

@article{wetzstein2020inference,
  title={Inference in artificial intelligence with deep optics and photonics},
  author={Wetzstein, Gordon and Ozcan, Aydogan and Gigan, Sylvain and Fan, Shanhui and Englund, Dirk and Solja{\v{c}}i{\'c}, Marin and Denz, Cornelia and Miller, David AB and Psaltis, Demetri},
  journal={Nature},
  volume={588},
  number={7836},
  pages={39--47},
  year={2020},
  publisher={Nature Publishing Group UK London}
}

@article{a2025self,
  title={Self-configuring high-speed multi-plane light conversion},
  author={A. Rocha, Jos{\'e} C and B{\=u}tait{\.e}, Un{\.e} G and Carpenter, Joel and Phillips, David B},
  journal={Nature communications},
  volume={17},
  number={1},
  pages={73},
  year={2025},
  publisher={Nature Publishing Group UK London}
}

@article{zhang2025structured,
  title={Structured light meets machine intelligence},
  author={Zhang, Zilong and Kong, Lingyu and Zhang, Lianghaoyue and Pan, Xiangyang and Das, Trishita and Wang, Benquan and Liu, Baolei and Wang, Fan and Nape, Isaac and Shen, Yijie and others},
  journal={eLight},
  volume={5},
  number={1},
  pages={1--35},
  year={2025},
  publisher={Springer}
}

@article{reck1994experimental,
  title={Experimental realization of any discrete unitary operator},
  author={Reck, Michael and Zeilinger, Anton and Bernstein, Herbert J and Bertani, Philip},
  journal={Physical review letters},
  volume={73},
  number={1},
  pages={58},
  year={1994},
  publisher={APS}
}

@article{morizur2010programmable,
  title={Programmable unitary spatial mode manipulation},
  author={Morizur, Jean-Fran{\c{c}}ois and Nicholls, Lachlan and Jian, Pu and Armstrong, Seiji and Treps, Nicolas and Hage, Boris and Hsu, Magnus and Bowen, Warwick and Janousek, Jiri and Bachor, Hans-A},
  journal={Journal of the Optical Society of America A},
  volume={27},
  number={11},
  pages={2524--2531},
  year={2010},
  publisher={Optical Society of America}
}
\bibliographystyle{ieeetr}

\vspace{1in}
\section*{Acknowledgments and funding}
I.N. acknowledges financial support from the Machine Intelligence and Neural Discovery (MIND) Institute and the South African Quantum Technologies Initiative (SA QuTI). I.S. acknowledges financial support from the National Institute for Theoretical and Computational Sciences (NITheCS).\\

\section*{Author contributions}
N.A led the implementation of the QNN and translation to an ONN model with support from A.G and M.K. . E.A. and J.S contributed to code development of the QNN model. P.O. and I.S. contributed to the theory and model translation. All the authors contributed to writing and editing the manuscript. I.N. conceived and supervised the project.\\

\section*{Competing interests}
The authors have no competing interests to declare.
\end{document}